\documentclass[twocolumn]{openjournal}

\usepackage{graphicx}
\usepackage{xcolor}
\usepackage{url}
\makeatletter
\def\frontmatter@title@below{\vspace*{0.1in}}
\def\frontmatter@above@affilgroup{\vspace*{0.08in}}
\makeatother

\begin{document}

\title{At core collapse, most Gaia black hole companions were largely convective pre-main-sequence stars}

\author{Serat M. Saad\altaffilmark{1}}
\altaffiltext{1}{saad.104@osu.edu}
\affiliation{Department of Astronomy, The Ohio State University, 140 West 18th Avenue,
Columbus, OH 43210, USA}
\affiliation{Center for Cosmology and Astroparticle Physics, The Ohio State University, Columbus, OH 43210, USA}

\author{K. Z. Stanek\altaffilmark{2}}
\altaffiltext{2}{stanek.32@osu.edu}
\affiliation{Department of Astronomy, The Ohio State University, 140 West 18th Avenue,
Columbus, OH 43210, USA}
\affiliation{Center for Cosmology and Astroparticle Physics, The Ohio State University, Columbus, OH 43210, USA}

\begin{abstract} 
Black holes discovered by Gaia have surprisingly low-mass stellar companions. If the two stars in the binary were formed at the same time, we expect the black hole progenitor to expire long before its companion fully contracts onto the main sequence. We show that this is indeed the case for the 23 Gaia black holes whose companions have not experienced a significant mass loss, using a published initial-final mass relation for black hole progenitors, and stellar evolution models. In 22 of the 23 systems the black hole formed 3.5 to 9.6 Myr after birth, well before its companion reached the zero-age main sequence. At that time the median companion had a radius $\sim$1.5 times its ZAMS radius, and its outer convective zone held $\sim$70\% of its mass rather than the few percent of a main-sequence star. Any ejected material that these inflated companions captured when their black holes formed would therefore leave a much weaker surface signature than in a main-sequence star.
\end{abstract}

\section{Introduction}

We have gotten used to the idea that stellar-mass black holes indeed exist, but they are still hard to find. For decades, starting with Cygnus X-1 \citep{1972Natur.235..271B, 1972Natur.235...37W}, nearly all known stellar-mass black holes were found in X-ray binaries, where accretion from a companion star makes them detectable. Yet, population synthesis models predict approximately $10^8$ stellar-mass black holes in the Milky Way, with $\sim 10^7$ of them in binaries \citep[e.g.,][]{2020A&A...638A..94O}, and most of them are expected to be non-interacting and therefore difficult to identify. Gravitational-wave detections show that black holes also form in binaries \citep{2016PhRvL.116f1102A, 2023PhRvX..13d1039A}, but they only probe pairs of black holes or neutron stars in orbits tight enough to merge, all in distant galaxies.

Early detections of dormant black holes in binaries came from radial-velocity measurements of stars in globular clusters. \citet{2018MNRAS.475L..15G, 2019A&A...632A...3G} identified systems in NGC 3201 whose companion stars show radial-velocity variations consistent with unseen black holes. A major advance came with astrometric binaries from the Gaia mission. Gaia BH1 and Gaia BH2 were identified from Gaia astrometry combined with ground-based spectroscopy. Both contain black holes of $\sim$9 $M_{\odot}$ orbiting ordinary stars with no sign of accretion. Gaia BH1 is a Sun-like star on a 186 day orbit \citep{2023MNRAS.518.1057E}, and Gaia BH2 is a red giant on a 1277 day orbit \citep{2023MNRAS.521.4323E}.

Gaia BH3 was found by \citet{2024A&A...686L...2G} in pre-release astrometry for the fourth Gaia data release. Its black hole has a mass of $\sim$33 $M_{\odot}$. Its companion is an old, very metal-poor giant with $\rm [Fe/H] \simeq -2.6$, on a highly eccentric orbit with a period of 11.6 yr. Together, Gaia BH1, BH2 and BH3 showed that astrometry can find black holes that are otherwise invisible.

Gaia Data Release 4 (DR4) was published in December 2026. \citet{2026arXiv261204279G} identified 23 new dormant black holes in binaries, which brings the number of high-confidence Gaia black holes from three to 26, allowing for much more meaningful population studies. These systems were selected from well-determined orbits with unseen companions more massive than 5 $M_{\odot}$ and more than twice the mass of the visible star. Most of the black holes have masses below 20 $M_{\odot}$, and one new system, Gaia BH15, has $\sim$37 $M_{\odot}$, more than Gaia BH3. In one system the companion is a white dwarf, and in two it is a hot subdwarf (sdB).

A star massive enough to produce one of these black holes ends its life within $\sim$10 Myr, while a solar-mass star needs several tens of Myr to contract onto the main sequence. If the two stars were born together, the companion was therefore still a pre-main-sequence star when the black hole formed. This point has been raised before, as we discuss in Section~\ref{sec:robust}. A low-mass pre-main-sequence star is larger than it will be on the main sequence, and much more of its mass is in its outer convective zone.

In this paper we apply this timing argument to the Gaia black holes. For the 23 systems whose companions have not lost mass, we compare the time at which each black hole formed with the time its companion needs to reach the main sequence. We also compute the radius of each companion and the fraction of its mass in the outer convective zone at that time.

\section{Sample \& Method}

We take the masses of the companion and the black hole for all 26 systems from the Gaia DR4 table \texttt{gaiadr4.bh\_two\_body\_orbit}, and we treat their lower and upper bounds as the 16th and 84th percentiles. We leave out three systems because their companions have lost mass, and so their initial mass is unknown. These are Gaia BH6 and BH10, with sdB companions, and Gaia BH21, with a white dwarf companion. The remaining 23 companions have masses ranging from 0.71 to 2.18 $M_\odot$.

We assume that the black hole progenitor and its companion were born at the same time. We call the time of black hole formation $t_{\rm event}$, and we set it equal to the lifetime of the progenitor.

We obtain the progenitor mass in $M_{\odot}$ from the black hole mass using Equation~(3) of \citet{2022ApJ...941..116R},

\begin{equation}
    M_{\rm BH} = 0.4652 M_{\rm prog} - 3.2917.
\end{equation}

This relation is a linear fit to the black hole masses of the zero-metallicity core-collapse models of \citet{2014ApJ...783...10S}, exploded with the N20 engine of \citet{2016ApJ...821...38S}, with initial masses ranging from 15 to 70 $M_{\odot}$. This relation can be applied to any metallicity below an initial mass of $\sim$40 $M_{\odot}$ \citep{2022ApJ...941..116R}. We use the inverse of this relation for all black holes, and we discuss this choice in Section~\ref{sec:robust}.

Using this equation we find the progenitor masses of the Gaia black holes ranging from 20 to 87 $M_\odot$. The progenitors of Gaia BH3 (74 $M_{\odot}$) and Gaia BH15 (87 $M_{\odot}$) lie above the fitted range, where the lifetime changes little with mass.

We take the progenitor lifetime from the PAdova and TRieste Stellar Evolution Code (PARSEC) v1.2S isochrones \citep{2012MNRAS.427..127B, 2014MNRAS.445.4287T, 2015MNRAS.452.1068C} at solar metallicity with ages from $\log t = 6.0$ to $8.6$ in steps of 0.05. The lifetime of a star of a given initial mass is the age of the isochrone on which it is the most massive star left. For our progenitors this gives us $t_{\rm event}$ of 3.5 to 9.6 Myr.

We take the time at which the companion reaches the zero-age main sequence (ZAMS) from the same isochrones. It is the first age at which the radius of a star of that mass comes within 2\% of its minimum, and we require this time to decrease with mass. We repeat this for $[\rm M/H] = -0.5$ and $+0.25$.

For the structure of the companion at $t_{\rm event}$ we use the PARSEC v2.0 tracks \citep{2022A&A...665A.126N} for non-rotating stars with $Z=0.014$. These tracks list the radius and the mass fraction of the outer convective zone, $M_{\rm conv} / M_{\rm total}$, at each age. Here the ZAMS is the first model after the contraction phase in which contraction supplies less than 1\% of the luminosity, and $R_{\rm ZAMS}$ is the radius of that model. The ZAMS arrival times from the two definitions agree to within 15\% for our companions. We interpolate each quantity linearly in log age along the tracks and linearly in mass between them. The tracks at 0.7 $M_{\odot}$ and below do not list $M_{\rm conv} / M_{\rm total}$. Consequently, we cannot determine this quantity for the two companions of 0.71 $M_{\odot}$, which are Gaia BH5 and BH20. This leaves us with 21 companions in total with a value of $M_{\rm conv} / M_{\rm total}$.

We use the mass ranges from the Gaia DR4 table for the error bars. We carry the black hole mass range through the relation above and the lifetime to a range in $t_{\rm event}$. We do not include the uncertainties of the stellar models. 

\section{Results \& Discussion}

\subsection{Black hole formation before the main sequence}

\begin{figure}
\centering
\includegraphics[width=\columnwidth]{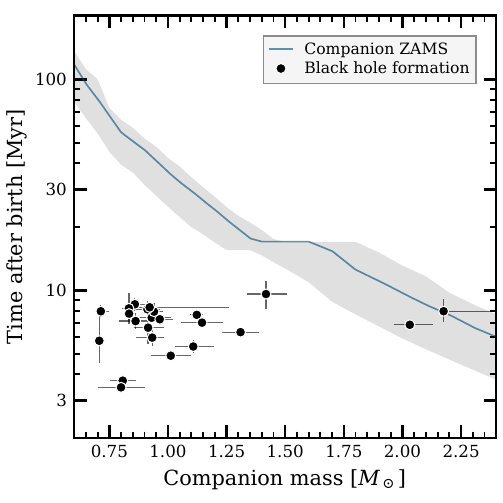}
\caption{Time of black hole formation (dots) compared with the time the companion needs to reach the zero-age main sequence (ZAMS, blue line) in the PARSEC stellar evolution models. Each dot is one Gaia black hole, placed at the mass of its companion and at the lifetime of its progenitor. The gray band shows the ZAMS time for $\rm [M/H] = -0.5$ and $+0.25$. Error bars show the 16th to 84th percentile ranges of the companion mass and of the black hole formation time. We do not show the three systems with evolved companions (Gaia BH6, BH10, and BH21).}
\label{fig:time}
\end{figure}

In Figure~\ref{fig:time}, we compare $t_{\rm event}$ with the time each companion needs to reach the ZAMS. We find that the black holes formed 3.5 to 9.6 Myr after birth, while their companions reach the ZAMS after 8 to 79 Myr. We find that in 22 of the 23 systems the black hole formed before its companion reached the ZAMS, and in 20 of them the companion needed more than twice as long. For the median system, the companion required $\sim$6 times longer to reach the ZAMS than its black hole took to form. The exception is Gaia BH17, whose 2.18 $M_\odot$ companion reached the ZAMS after 7.9 Myr, which is around the time its black hole formed. We find Gaia BH14, with a 2.03 $M_{\odot}$ companion, close to the line, with the black hole at 6.9 Myr and the ZAMS at 9.3 Myr. The gray band in Figure~\ref{fig:time} shows the effect of the companion metallicity. A metal-poor companion reaches the ZAMS sooner than a solar-metallicity one, and a metal-rich companion reaches it later. We repeat the comparison with all companions at $\rm [M/H] = -0.5$. In this case we find that the black hole formed before its companion reached the ZAMS in 21 of the 23 systems, one fewer than at solar metallicity. The extra exception is Gaia BH14, whose companion now reaches the ZAMS at 5.7 Myr, before its black hole formed at 6.9 Myr. We then repeat the comparison with all companions at $\rm [M/H] = +0.25$. In this case we find that the black hole formed first in all 23 systems, including Gaia BH17, whose companion now reaches the ZAMS at 10.2 Myr, after its black hole formed at 8.0 Myr.

\subsection{Radius and convective zone at black hole formation}

\begin{figure}
\centering
\includegraphics[width=\columnwidth]{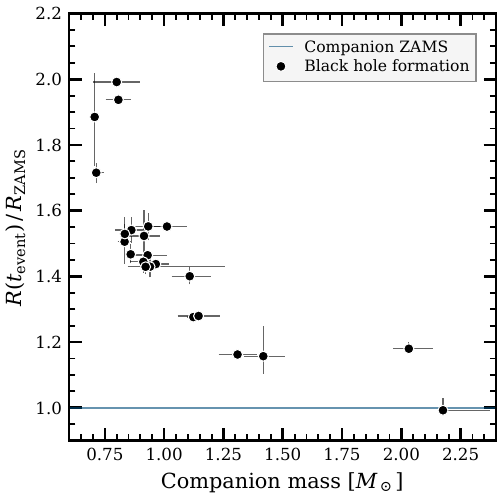}
\caption{Radius of the companion at the time of black hole formation, $t_{\rm event}$, in units of its ZAMS radius, in the PARSEC stellar evolution models. Dots and error bars are as in Figure~\ref{fig:time}. The blue line marks the ZAMS radius.}
\label{fig:radius}
\end{figure}

In Figure~\ref{fig:radius}, we show the radius of each companion at $t_{\rm event}$ in units of its ZAMS radius. We find a median of $\sim$1.5, with values ranging from 0.99 to 1.99. We find that 17 companions were more than 1.4 times larger than on the ZAMS. The ratio is largest for the lowest-mass companions and for the most massive black holes (Gaia BH3 and BH15), because their progenitors died first.

\begin{figure}
\centering
\includegraphics[width=\columnwidth]{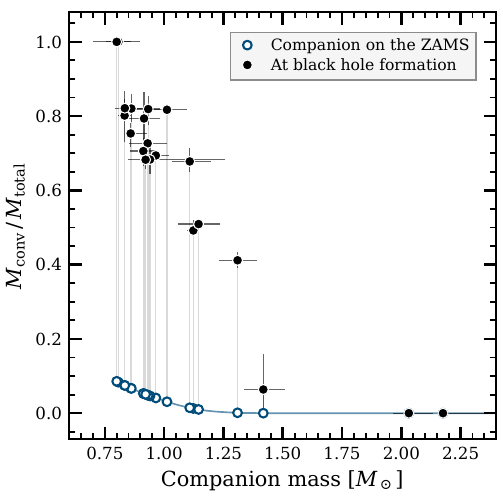}
\caption{Fraction of the companion mass in the outer convective zone in the PARSEC stellar evolution models. Black dots show this fraction at the time of black hole formation, $t_{\rm event}$, with error bars as in Figure~\ref{fig:time}. Open blue circles show the same stars on the ZAMS, and gray lines join the two values for each companion. The blue curve shows the ZAMS value as a function of mass. We do not show Gaia BH5 and BH20, because the PARSEC tracks at 0.7 $M_{\odot}$ and below do not list the convective zone mass. Gaia BH3 and BH15 overlap at a fraction of 1.}
\label{fig:conv}
\end{figure}

In Figure~\ref{fig:conv}, we show $M_{\rm conv} / M_{\rm total}$ at $t_{\rm event}$ and on the ZAMS. For the 21 companions shown in the figure, we find a median of $\sim$0.7, and 16 of them had more than half of their mass in the outer convective zone. We find a value of 1.00 for Gaia BH3 and BH15. So, their companions were still convective throughout. On the ZAMS the same stars have $M_{\rm conv} / M_{\rm total}$ below 0.09, and a 1 $M_{\odot}$ star has 0.03. We find that the two companions above 2 $M_{\odot}$, Gaia BH14 and BH17, had no outer convective zone at $t_{\rm event}$, as on the ZAMS.

\subsection{Robustness and comparison with previous work}\label{sec:robust}

We repeat the calculation with two other sets of stellar models to test how much our result depends on the models. First, we use the MESA Isochrones and Stellar Tracks (MIST) v1.2 isochrones and tracks \citep{2016ApJS..222....8D, 2016ApJ...823..102C} at solar metallicity, with rotation at $v/v_{\rm crit} = 0.4$, for the progenitor lifetimes, the ZAMS arrival times and the radii. We define the lifetime in the same way as for PARSEC, and we take the ZAMS arrival from the MIST equivalent evolutionary point that marks the ZAMS. With MIST we find event times of 3.8 to 9.9 Myr, which are $\sim$4\% longer than in PARSEC for the median system. We find that the ZAMS arrival times from MIST agree with PARSEC to within $\sim$20\%. With MIST we find the same count of 22 of 23 systems, with the same exception, Gaia BH17. We find a median radius ratio of 1.50, with values ranging from 0.99 to 1.99, and we find that 17 companions were more than 1.4 times larger than on the ZAMS. Second, we need the mass of the outer convective zone, which the public MIST tracks do not list. So, we use the \citet{2015A&A...577A..42B} models for this quantity, together with the MIST event times. These models cover stars up to 1.4 $M_{\odot}$, and we find that their ZAMS arrival times agree with PARSEC to within 10\%. For the 20 companions in this mass range, we find a median $M_{\rm conv} / M_{\rm total}$ at $t_{\rm event}$ of 0.65, with values ranging from 0.34 to 0.95. We find that 17 of them had more than half of their mass in the outer convective zone. So, we find the same result with all three sets of models.

Our result rests on the difference between two time scales. Stars massive enough to leave the observed black holes live about 10 Myr or less, while stars of 0.7 to 1.4 $M_{\odot}$ need 17 to 81 Myr to contract onto the main sequence. Our choice of progenitor mass works against our result. At higher mass and higher metallicity, winds lower the remnant mass, so a given black hole needs a heavier progenitor. The zero-metallicity relation of \citet{2022ApJ...941..116R}, based on the models of \citet{2014ApJ...783...10S}, therefore gives the lightest progenitor and so the longest lifetime. To reverse the result, a 1.4 $M_{\odot}$ companion would need a progenitor lighter than 13 $M_{\odot}$, and a 1 $M_{\odot}$ companion one lighter than 8.5 $M_{\odot}$. The lightest progenitor in our sample has 20 $M_{\odot}$. In a failed supernova of a red supergiant, the black hole is expected to keep only the helium core of the progenitor, because the hydrogen envelope is lost \citep{2014ApJ...785...28K, 2016ApJ...821...38S}. To test this, we also set the helium core mass at death equal to the black hole mass in the MIST models, at $\rm [Fe/H] = -2.5$ for Gaia BH3 and BH15, whose black holes are heavier than any solar-metallicity helium core. In this case we find progenitors of 19 to 77 $M_{\odot}$ and $t_{\rm event}$ of 4.3 to 10.7 Myr, and we find that the black hole still formed before its companion reached the ZAMS in 22 of the 23 systems.

The idea that the companion was still on the pre-main sequence is not entirely new. It was proposed for the donors of some black hole low-mass X-ray binaries by \citet{2006ApJ...653L.137I}, and it was noted for Gaia BH1 by \citet[their Section 8.4]{2023MNRAS.518.1057E}. It was also listed as a caveat by \citet{2026ApJ..1006...13O}, whose binary models start both stars on the main sequence. Binaries at the stage before the collapse are observed in the Large Magellanic Cloud, where early B stars with low-mass companions that are still contracting were found by \citet{2015ApJ...801..113M}.

\subsection{Implications and limitations}

Stellar-mass black holes most likely form in failed supernovae, in which the massive star collapses without a bright explosion \citep[e.g.,][]{2008ApJ...684.1336K, 2013ApJ...769..109L, 2017MNRAS.468.4968A, 2026OJAp....969299F}, but alternative models have been proposed \citep[e.g.,][]{2025ApJ...987..164B}. If any material from the inner layers of the star is ejected during the collapse, the companion can capture some of it. In the black hole X-ray binary GRO J1655$-$40, an excess of alpha elements in the companion was taken as evidence of captured ejecta \citep{1999Natur.401..142I}. Captured material is mixed through the outer convective zone. For the X-ray binaries A0620$-$00 and XTE J1118$+$480, \citet{2004ApJ...609..988G, 2008ApJ...679..732G} already assumed the companion to be pre-main-sequence at the time the black hole formed, with a convective zone of about 0.65 $M_{\odot}$ for a 1 $M_{\odot}$ star, in line with our values.

For the 17 companions between 0.8 and 1.2 $M_{\odot}$, this zone held 0.55 to 0.83 $M_{\odot}$ at $t_{\rm event}$, a median of 15 times more mass than on the ZAMS. A larger star also captures more of any ejected material. We take the capture cross section to be the larger of the geometric cross section and the Bondi-Hoyle cross section, $\pi (G M_\star/v^2)^2$, where $v$ is the velocity of the ejecta \citep{1944MNRAS.104..273B}. For fast ejecta the geometric term dominates, and we find that at $t_{\rm event}$ it was a median of 2.2 times larger than on the ZAMS. For ejecta slower than $\sim$400--500 km s$^{-1}$ the Bondi-Hoyle term dominates, and it does not depend on the stellar radius. Most of the heavy elements are in this slower, inner part of the ejecta. The Bondi-Hoyle term increases the captured mass for any companion, but it is the same for a pre-main-sequence and a main-sequence star of the same mass. So, for the same ejecta, we find that the surface abundance enhancement would be a median of $\sim$7 to $\sim$15 times smaller than if the companion had already reached the ZAMS, and $\sim$3 to $\sim$50 times smaller across the sample. A weak abundance signal today therefore does not rule out capture. 

This differs from earlier work on the Gaia black holes, which used the present-day envelope of the companion. For Gaia BH1, the normal abundances of the G star were taken to suggest little pollution, because its thin convective envelope would make mixing inefficient \citep{2023MNRAS.518.1057E}, and for Gaia BH2 and BH3 the ejecta were diluted in the present-day envelope of the giant \citep{2023MNRAS.521.4323E, ElBadry2024BH3}. To look for signs of captured ejecta, the best targets are the companions with the smallest convective zones when their black holes formed, which in our sample are the three most massive ones, Gaia BH13, BH14 and BH17. Gaia BH4, on a 1.9 d orbit, is also of interest, because its companion likely intercepted far more of any ejecta than those in the wider systems.

Our result depends on a few assumptions. We assume that the two stars were born together. \citet{2026arXiv261204307M} found that $\sim$43\% of the detected Gaia black holes formed in young star clusters. A companion dynamically acquired within the same young cluster would generally have a similar age to the black hole progenitor, although it would not necessarily have been part of the original binary. A companion acquired substantially later could have a different evolutionary age. We also assume that each companion had its final mass from birth, as in the tracks we use. A young star still gains mass from its disk, but models that include this accretion follow the classical tracks to within a factor of two in age after the first 0.1 Myr \citep{2018A&A...618A.132K}. Using the accretion history of \citet{2018A&A...618A.132K}, we find that the companions had 97 to 100\% of their final mass at $t_{\rm event}$, with a median of 99\%. The largest difference is for Gaia BH15, whose progenitor died first, at 3.5 Myr, when its companion had 97\% of its final mass.

\subsection{Summary}

Black holes form fast, and their low-mass companions grow up slowly. We compare the time at which each Gaia black hole formed with the time its companion needs to reach the zero-age main sequence. We find that in 22 of 23 systems the black hole formed before the companion star reached the ZAMS. At that time the median companion was $\sim$1.5 times larger than on the ZAMS and had $\sim$70\% of its mass in its outer convective zone, compared with less than 9\% on the ZAMS. We find the same result when using other stellar models. Models of the surface abundances of these companions, and of how the black hole formation affected them, need to account for the vastly different evolutionary timescales of Gaia black hole progenitors and their low-mass companions.

\section*{Acknowledgments}
We thank Chris Kochanek, Julia Fancher, Dom Rowan, and Todd Thompson for useful discussions and comments.

SMS is supported by a graduate fellowship awarded by The Ohio State University.  KZS is partially supported by NSF grants AST-2307385 and AST-2407206.

This work has made use of data from the European Space Agency (ESA) mission \textit{Gaia} (\url{https://www.cosmos.esa.int/gaia}), processed by the \textit{Gaia} Data Processing and Analysis Consortium (DPAC, \url{https://www.cosmos.esa.int/web/gaia/dpac/consortium}). Funding for the DPAC has been provided by national institutions, in particular the institutions participating in the \textit{Gaia} Multilateral Agreement.

We used AI models, primarily Anthropic's Claude Code with Opus 5.5, to assist with data analysis and figure preparation in this project. We reviewed and verified all AI-generated code and take full responsibility for the results. The research question, scientific ideas, interpretation, and the text of this paper are our own.

\bibliographystyle{mnras}
\bibliography{references}

\end{document}